\documentclass[10pt,journal]{IEEEtran}

\usepackage{amsmath,amssymb}
\usepackage{amsthm}
\usepackage{graphicx}
\usepackage{url}
\usepackage{algorithm}
\usepackage{algpseudocode}
\usepackage{booktabs}
\usepackage{array}

\newtheorem{proposition}{Proposition}
\newtheorem{theorem}{Theorem}
\newtheorem{corollary}{Corollary}
\newtheorem{definition}{Definition}

\newcommand{\eg}{e_{\mathrm{g}}}
\newcommand{\Thold}{T_{\mathrm{hold}}}
\newcommand{\Tscan}{T_{\mathrm{scan}}}
\newcommand{\Tint}{T_{\mathrm{int}}}
\newcommand{\Trc}{T_{\mathrm{rc}}}
\newcommand{\Tdelay}{T_{\mathrm{delay}}}
\newcommand{\Ccool}{C_{\mathrm{cool}}}
\newcommand{\Bmax}{B_{\max}}
\newcommand{\Nmis}{N_{\mathrm{mis}}}
\newcommand{\Nexp}{N_{\mathrm{exp}}}
\newcommand{\Nundel}{N_{\mathrm{undel}}}
\newcommand{\Tconv}{T_{\mathrm{conv}}}
\newcommand{\Llease}{L_{\mathrm{lease}}}
\newcommand{\Gguard}{G_{\mathrm{guard}}}

\title{Version Fencing and Cost Bounds for Long-Lived Connection Migration Under Topology Churn}

\author{Yirong~Zhuang
\thanks{The author is with the R\&D Cloud Operation Center, China Telecom Research Institute, Guangzhou 510630, China (e-mail: zhuangyir@chinatelecom.cn; ORCID: 0000-0003-4956-0351).}}

\begin{document}
\maketitle

\begin{abstract}
Cloud-native gateways carry millions of WebSocket connections holding session state on back-end instances. When autoscaling, rolling updates or failures change the instance set, consistent-hash ownership moves and some connections must migrate, yet messages keep arriving at bindings that no longer match the new ring. We formulate an \emph{online gating problem} (OGP) under routing correctness, bounded staleness, migration liveness, delivery availability and control-plane write-budget constraints, separating the \emph{gate} (when, which and how many to migrate) from \emph{delivery semantics} for messages on stale bindings. We propose \emph{version fencing with bounded-stale routing}: bindings are (instance, epoch) pairs, the epoch enters the delivery path, mapping-unchanged bindings are lazily promoted, and messages on stale bindings wait in per-bot queues flushed in order after re-binding or expired at a deadline. Under a single-gateway single-writer model with stateless gateways, fallible instances and epoch-checked writes, we prove that among the three canonical stale-binding dispositions (ring, sticky, fence), ring cannot guarantee correctness and convergence, sticky is feasible only while the old instance survives, and fence-and-hold alone gives zero misrouting, bounded staleness and delivery availability; a lease-based multi-gateway extension is proved safe under bounded clock skew. We derive exact convergence counting, a per-bot churn bound, and closed-form or budget-inverted settings for tolerance, quiet window, cooldown, batch cap and hold deadline. Simulation, state-space checking, a 1{,}000-client prototype and direct bound checks show that, for feasible batches ($B\le58$), graded tolerance cuts cost by 45.4\,\% versus same-window blocking and 25.4\,\% versus the best uniform window.
\end{abstract}


\section{Introduction}

Carrier cloud-native platforms host production, network-automation and real-time assistant workloads on shared infrastructure. Computing-aware traffic steering (CATS)~\cite{cats} requires service affinity to be preserved while the selected service instance changes. A typical multi-tenant back-end spreads millions of persistent WebSocket connections~\cite{rfc6455}---bot control channels, device agents, collaborative sessions---over plugin instances by consistent hashing~\cite{karger97}: a control plane maintains the hash ring and a gateway forwards messages along it. When autoscaling, rolling updates or failures add or remove instances, ring ownership shifts and a fraction of connections must migrate. Unlike stateless HTTP requests, a WebSocket session carries subscriptions, authentication context, sequence numbers and buffers on a specific instance, so moving it involves re-establishment, route update and state handoff.

Prior work addresses pieces of this problem: connection-layer migration~\cite{tgw25,zephyr26,hermes25} cuts interruption and loss to milliseconds, instance-level live migration~\cite{kubespt25,swiftbaton26,shadow26} moves process state, and rebalancing and autoscaling~\cite{hpa,rodriguez19,stomp26} decide when to scale and which connections to move. These answer \emph{how} to move and \emph{when} to scale, but leave a sharper question: \emph{to whom should a message be delivered at the moment of change, after the ring has moved and before migration completes?}

We identify three gaps. \emph{First, migration gating and delivery semantics are conflated.} A quiet window, cooldown and batch cap only decide when to migrate; if the gateway keeps forwarding by its local ring snapshot while migration is blocked or in flight, messages reach instances that do not hold the session (misrouting), and if it forwards stickily to the old binding, messages are lost once that instance dies. In our simulation, a blocking scheme with ring forwarding still produced about 60{,}600 misrouted messages under 45-s periodic churn. \emph{Second, the feasibility of alternative semantics is unstated.} Sticky forwarding is optimal while the old instance survives---no holding, no misrouting, cheaper than fencing---so its validity hinges on instance survival, which scale-in or node failure cannot assume. \emph{Third, blocking has no cost bound.} Holding delays or expires messages at a cost growing with stale duration, yet evaluations often count only migrations and holding while ignoring delivery failures: lazy reconnect never migrates and reports zero cost, yet drops messages to dead instances, and batches beyond the write budget place conclusions outside the feasible region.

We formulate the problem as an \emph{online gating problem} (OGP) and separate scheduling into a \emph{gate} and a \emph{delivery semantics}. Our protocol, \emph{version fencing with bounded-stale routing}, places the ring epoch inside the delivery path: bindings are (instance, epoch) pairs, mapping-unchanged bindings are lazily promoted instead of migrated, and messages arriving on stale bindings enter bounded hold queues and are delivered in order after re-binding or explicitly expired at a deadline. The analysis is scoped to a \emph{single-gateway single-writer} model (one gateway maintains a bot's binding, caches no session context, and instances may fail mid-migration); for multi-replica gateways we prove a lease extension safe under bounded clock skew (Theorem~4).

Our contributions are fourfold:
\begin{itemize}
\item \emph{Model and feasibility structure:} we formalize OGP with constraints (C1)--(C7) and prove that under A0, among the three canonical stale-binding dispositions (ring, sticky, fence) only fence-and-hold satisfies zero misrouting, bounded staleness and delivery availability (Proposition~1), with a threshold structure for gating (Proposition~2).
\item \emph{Protocol and guarantees:} rules P1--P7, with proofs of safety and $\Thold$-bounded staleness for arbitrary change sequences and fail-stop instances (Theorem~1), an exact convergence-counting formula (Theorem~2), and a per-bot staleness bound under sustained churn (Theorem~3). A lease protocol for multi-gateway deployments admits at most one valid lease holder and bounds the handoff wait (Theorem~4).
\item \emph{Cost bounds and parameter derivation:} closed-form or budget-inverted formulas for tolerance $W_l$, quiet window $S^{*}(\varepsilon)$, cooldown $\Ccool(\lambda)$, batch cap $\Bmax$ and the feasible hold deadline, with an explicit complexity bound for the control-plane round (Algorithms~1 and 2).
\item \emph{Validation inside the feasible region:} simulation, state-space checking (71{,}241 states), a prototype with 1{,}000 real WebSocket clients and direct checks of Theorems~3 and 4 verify the counting, feasibility and staleness bounds, show that graded tolerance beats uniform windows at the feasible batch cap across 27 cost-weight settings, and delimit where the advantage disappears.
\end{itemize}

\section{Related Work}

\subsection{Consistent Hashing and Session-Persistent Routing}
Consistent hashing~\cite{karger97} remaps only about $K/N$ keys when a node joins or leaves and underlies distributed stores and balancers~\cite{dynamo07,maglev16}; Rendezvous hashing~\cite{thaler98} ranks nodes per key, and we repeat the comparison on HRW in Section~VI. Jump Hash~\cite{lamping14} uses $O(1)$ memory but cannot remove arbitrary nodes, AnchorHash~\cite{anchor21} supports arbitrary additions and removals with anchored virtual nodes, and bounded-load hashing~\cite{boundedload18} caps per-bin load by remapping overflow keys along a walk. Maglev~\cite{maglev16} pairs consistent hashing with per-connection tracking in a software L4 balancer; it picks a backend per flow but neither tracks application sessions nor defines what happens to messages for a binding being migrated. Gateway implementations expose session persistence through cookies or headers~\cite{gep1619}, pinning a client to a backend without delivery semantics, queue or expiry while the pin moves. Yuz~\cite{yuz23} and DPPLCF~\cite{dpplcf36} balance new flows, not messages on stale bindings; carrying a ring version in packets anticipates our ``epoch enters the delivery path'' but targets version coexistence, not a delivery fence with rebinding.

\subsection{Connection-Layer and Instance-Layer Migration}
At the connection layer, TGW~\cite{tgw25} bounds worst-case loss during cross-cluster gateway migration, Zephyr~\cite{zephyr26} buffers in-flight packets with eBPF and reuses TLS state for about 4.1~ms pause with zero loss, and Hermes~\cite{hermes25} accelerates L7 load balancing via userspace-directed I/O notifications. These preserve transport state rather than application-layer session state (subscriptions, sequence numbers, authentication context). At the instance layer, KubeSPT~\cite{kubespt25} checkpoints stateful pods, SwiftBaton~\cite{swiftbaton26} reconstructs containers in dependency-aware stages, and SHADOW~\cite{shadow26} switches traffic to shadow instances. They move the state of an instance, whereas we decide which, when and how many of thousands of connections migrate. Our protocol sits at the application and gateway layers and is \emph{orthogonal}: a faster connection layer shortens $\Tint$, directly reducing migration cost and $W$ in~\eqref{eq:W}. Hold-and-flush resembles SHADOW's ``source keeps serving and replaying'', but needs no shadow copies.

\subsection{Autoscaling, Rebalancing and Reconnect Storms}
Kubernetes HPA~\cite{hpa} scales pods from metrics, the descheduler~\cite{descheduler} rebalances replicas, and deadline-aware orchestration~\cite{rodriguez19}, in a lineage including Borg~\cite{borg15}, optimizes scaling decisions. Client-driven STOMP rebalancing~\cite{stomp26} migrates connections by subscription load with a 25\,\% anti-oscillation threshold, Konda~\cite{herd26} explains why rate limiting fails against reconnect storms, and a patent~\cite{patent30} discloses shared-storage session mapping with reconnection on migration. All act before or around migration; we address the delivery gap left open and show that ``migrate whenever the epoch mismatches''~\cite{patent30} triggers ineffective migrations on rollbacks (Section~III-B).

\subsection{Fencing Tokens and Epoch-Based Protection}
Fencing with a monotone token is classic in distributed systems: Chubby~\cite{chubby06} and its analyses~\cite{klepp16,klepp17}, GFS~\cite{gfs03} (chunk versions and leases against stale primaries), Spanner~\cite{spanner12}, Kafka~\cite{kafka16} (leader epoch) and HDFS~\cite{hdfs23} (generation stamps). They protect a \emph{shared write resource} from stale writers; our fence protects the \emph{delivery path of a session}: (a)~the epoch enters the gateway's validity test rather than only a storage comparison; (b)~with a single writer it reduces to ``never forward on stale bindings'' without token comparison, whereas multiple gateways need a lease plus token (Theorem~4); and (c)~beyond correctness we attach waiting, expiry and failure costs and derive hold-deadline and parameter formulas.

\emph{Positioning.} Prior work does not jointly provide (i)~a delivery-semantics feasibility classification under fallible instances, (ii)~deterministic convergence and bounded-staleness counting, (iii)~budget-inverted gating parameters validated at feasible control-plane load, and (iv)~a lease-based multi-gateway extension with explicit clock-skew conditions. The novelty lies in this formalization and its closed-loop bounds, not in the fence primitive.

\section{System Model and Online Gating Problem}

\subsection{System Composition, Premises and Migration Semantics}
\begin{figure*}[t]
\centering
\includegraphics[width=0.70\textwidth]{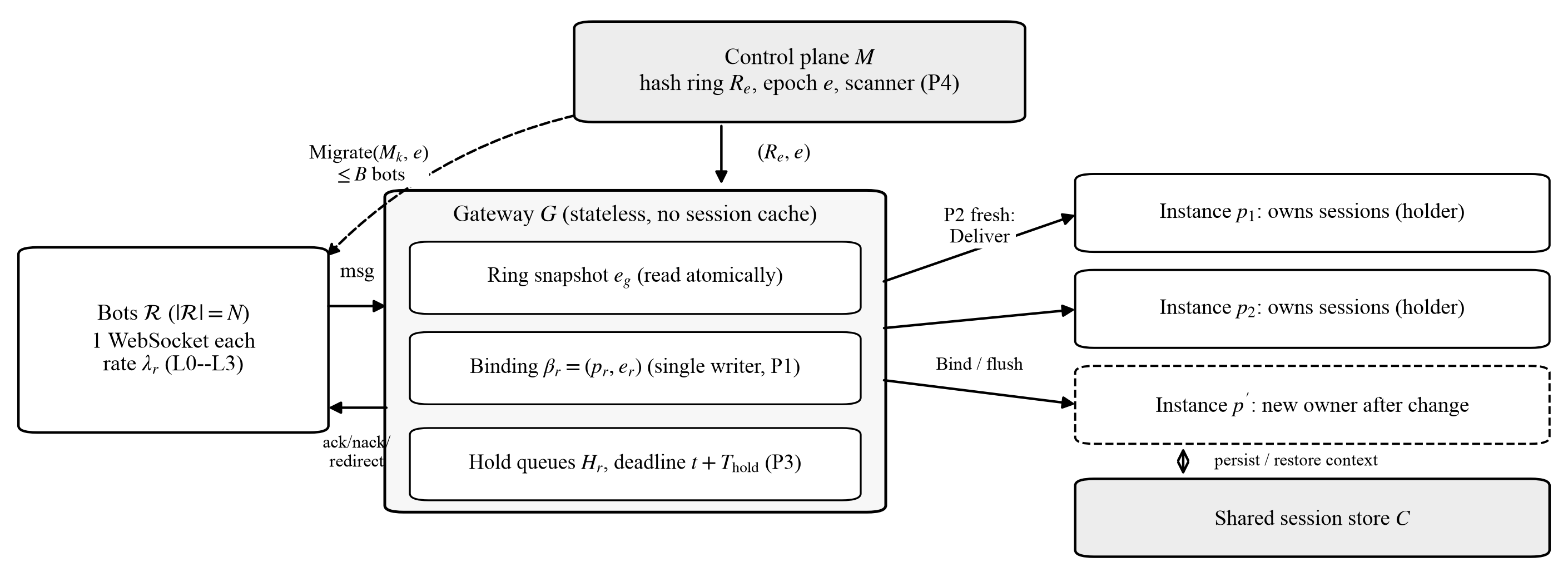}
\caption{System model and message paths. The gateway is stateless and maintains bindings as the single writer; messages on fresh bindings take the P2 fast path, messages on stale bindings are held in $H_r$ under rule P3, and binding updates occur only after Bind confirmation (P1).}
\label{fig:arch}
\end{figure*}

Let $\mathcal{R}$ ($|\mathcal{R}|=N$, fixed over the observation window) be the bots, $\mathcal{P}$ the plugin instances, $C$ the shared session store, $G$ the stateless gateway and $M$ the control-plane manager (Fig.~\ref{fig:arch}). Each bot $r$ connects to $G$ over one WebSocket, and messages in both directions traverse $G$. Bot $r$'s session context---subscriptions, authentication context, sequence numbers and buffers---is held by an instance $p\in\mathcal{P}$ and persisted in $C$. When instances are added or removed, $M$ detects the change, increments an epoch $e$, and publishes the consistent-hash ring $(R_e,e)$ to $G$. $G$ keeps a ring snapshot with version $\eg$, and per bot a binding $\beta_r=(p_r,e_r)$ and a hold queue $H_r$. Ring ownership is $o_e(r)$. After a change, bindings with $p_r\neq o_e(r)$ exist; how messages on them are disposed of is the delivery semantics $f$.

We place all analysis under two premises:
\begin{itemize}
\item \textbf{A0 (Stateless gateway, fallible instances):} the gateway caches no session context and disposes of a message on a stale binding by one of three canonical dispositions---forward along the local ring snapshot (\texttt{ring}), forward stickily to the bound instance (\texttt{sticky}), or hold (fence). An instance may fail before migration completes and stops processing at once; $M$ updates the ring only after a failure-detection delay $\mathrm{det}$.
\item \textbf{Single-gateway single-writer:} at any time only one gateway maintains a bot's binding (assumption A2 in Section~IV-C); Theorem~4 extends safety to multiple gateways.
\end{itemize}
A0 matches deployments where session context lives on plugin instances while gateways merely forward; if gateways cached sessions, sticky forwarding would relax. Other dispositions are excluded by design: hedged delivery duplicates messages unless clients deduplicate; sender-side \texttt{nack} with retry shifts the burden to senders and is priced like expiry at weight $w_{\exp}$ (Section~VI-D); client resume tokens reduce to lazy reconnection, which cannot deliver to a failed instance.

\noindent\textbf{Reconnect-based migration.} Migration consists of five steps: (i)~$M$ issues epoch-carrying commands for at most $B$ bots at round $t_k=k\Tscan$; (ii)~after verifying that its local ring version equals the command epoch, $G$ sends a redirect to $r$, which closes the old connection; (iii)~$r$ opens a new WebSocket to $G$ and completes the handshake; (iv)~$G$ issues Bind to the target instance $p'$ and atomically updates the binding to $(p',\eg)$ only after $p'$ confirms it holds or has restored $r$'s context from $C$; (v)~$r$ resumes service. Steps (ii)--(iii) form the service interruption $\Tint$ (four-component Gamma model, calibrated at 1.05~s); steps (iii)--(iv), from redirect receipt to re-binding completion, take $\Trc$ (P99 18.0~ms on the prototype at $60\times$). Supplement Table~S3 summarizes the scales. Since $\Trc\ll\Tscan$, $\Tint\ll\Tscan$ and $\Tscan\ll\Thold$, migration fits within one round while holding spans rounds, justifying discrete rounds for scheduling and metering hold cost by continuous stale duration $D_r$.

\subsection{Topology Events and Activity Heterogeneity}
Instance additions and removals occur at $\tau_1<\tau_2<\cdots$, with $e(t)=\#\{i:\tau_i\le t\}$. By consistent hashing, one addition or removal changes ownership of about $1/|\mathcal{P}|$ of the bots (about $0.317N$ between 2 and 3 instances). Let $K_i$ be the number of bots whose ownership actually changes at event $i$; a change with $K_i>0$ is an \emph{effective change}. If two adjacent changes revert each other, the epoch advances twice while ownership is restored, creating label-outdated but not stale bindings that must be promoted rather than migrated; ``migrate on epoch mismatch''~\cite{patent30} thus causes ineffective migrations under churn and rollback.

Consecutive changes separated by less than $\Tscan$ form a \emph{churn episode} with $D\sim\mathrm{Exp}(\mu_r)$ ($\mu_r=1/120~\mathrm{s}^{-1}$ calibrated, $1/600~\mathrm{s}^{-1}$ sensitivity), and changes inside an episode arrive as a Poisson process of rate $\nu$ ($0.03~\mathrm{s}^{-1}$ calibrated; the 45-s churn of Section~VI-B corresponds to $\nu\approx0.044~\mathrm{s}^{-1}$). Scale-out and node failure are isolated changes ($\nu\to0$), scale-in and rolling updates have medium rate with $D\approx m/\nu$, and churn has long episodes in which graded tolerance must act as backstop. Operational event classifiers that look up $S$ in a table are thus unnecessary: only $\nu$ and $D$ affect gating.

Bot $r$ has arrival rate $\lambda_r$ in four classes (L0--L3: $0.001,0.05,0.5,2.0$~msg/s, baseline proportions 50/30/15/5, uniform and 80/15/4/1 as sensitivity scenarios). Activity enters only through three channels: migration cost $a_r=\eta\lambda_r\Tint+c_{\mathrm{ctrl}}$ (messages lost during interruption plus control-plane writes, in message-equivalents), waiting cost rate $\lambda_r/\Tdelay$, and per-message counts of expiry, misrouting and delivery failure. Because $a_r$ contains a constant independent of $\lambda$, the break-even waiting time $W_r^*$ strictly decreases in $\lambda_r$ (Proposition~2). With $\eta=0.3$, $\Tint=1.05$~s, $c_{\mathrm{ctrl}}=0.1$, $\Tdelay=60$~s and $\Thold=300$~s, $a_l=0.1003,0.1158,0.2575,0.7300$ for L0--L3 and $W_l=300,138.9,30.9,21.9$~s after truncation by $\Thold$.

\subsection{The Online Gating Problem}
At each round $t_k$, $M$ chooses a per-bot gate $\varphi_r(t_k)\in\{0,1\}$ (whether bot $r$ may migrate), a batch size $B(t_k)\in[1,\Bmax]$ and at most $B(t_k)$ stale bots (oldest stale first), and optionally applies a cooldown $C_l$ (rule P6). A uniform gate is the special case $\varphi_r=\varphi$; graded tolerance lets $\varphi_r$ depend on $r$'s class. The delivery semantics $f\in\{\texttt{ring},\texttt{sticky},\texttt{fence}\}$ is a deployment configuration. A policy $\pi=(f,\varphi,B(\cdot),C(\cdot))$ must be \emph{causal}: decisions at $t$ use only history $H_t$. Knowing future changes would reduce the problem to counting $\lceil K/\Bmax\rceil$; not knowing whether an episode has ended makes gating a sequential decision problem, so no fixed $S$ table is optimal for all episode dynamics.

The total cost over observation window $[0,T]$, in message-equivalents, is
\begin{equation}
\begin{aligned}
C_\pi=\;&\sum_{r\in\text{mig}}(\eta\lambda_r\Tint+c_{\mathrm{ctrl}})+\Nexp+\Nmis+w_u\Nundel\\
&+\frac{1}{\Tdelay}\int_0^T\!\sum_{r\in\mathrm{St}(t)}\lambda_r\mathbf{1}_{\text{held}}(r)\,dt
+\frac{\alpha_m}{\Thold}\int_0^T\! Q(t)\,dt
\end{aligned}
\label{eq:cost}
\end{equation}
where $\mathrm{St}(t)$ is the stale set, $\mathbf{1}_{\text{held}}(r)$ marks held bots, $\Nexp,\Nmis,\Nundel$ count expired, misrouted and undelivered (target unavailable) messages with $w_u=1$, $Q(t)=\sum_r|H_r(t)|\approx\sum_r\lambda_r\min(\mathrm{age}_r(t),\Thold)$, and $\alpha_m$ converts one message occupying memory for $\Thold$ into cost. All terms share the message-equivalent unit; Section~VI-D also varies the expiry weight around its baseline of one.

\noindent\textbf{Problem 1 (Online Gating Problem, OGP).} $\min_\pi\mathbb{E}[C_\pi]$ subject to:
(C1)~\emph{routing correctness}: $\Nmis=0$ for any change sequence and arrivals (pathwise, deterministic);
(C2)~\emph{bounded staleness}: every message is session-consistently delivered or explicitly discarded within $\Thold$ of sending;
(C3)~\emph{migration liveness}: $\Tconv\le\bar{T}$ for any finite change sequence, and continuous stale intervals satisfy $D_r\le W_{\max}$ under sustained churn;
(C4)~\emph{control-plane load}: at most $B$ commands per round and write queueing delay $t_{95}(B)\le\tau_w$, equivalently $B\le\Bmax$ (Proposition~6);
(C5)~\emph{causality} as above;
(C6)~\emph{delivery availability}: outside the failure-detection window $\mathrm{det}$, no delivery failure is caused by a failed bound instance;
(C7)~\emph{queue capacity}: $Q(t)\le Q_{\max}=M_{\mathrm{gw}}/s_{\mathrm{msg}}$ (gateway memory budget over message size).

Calibration uses Supplement Table~S3, $w_u=1$ and $B=58=\Bmax$. Exogenous budgets ($\varepsilon=0.1$ for the quiet window, $0.02$ for cooldown, $\tau_w=150$~ms, $M_{\mathrm{gw}}$) are distinct from calibrated assumptions ($\eta,\Tint,c_{\mathrm{ctrl}},\Tdelay,\Thold,\Tscan$, $\lambda$ classes) and derived quantities ($W_l,S^*,\Ccool,\Bmax$, lower bound on $\Thold$). Since $\alpha_m$ is uncalibrated, cost uses $\alpha_m=0$ except where Section~VI-D reports $\alpha_m=1$.

\subsection{Feasibility of Delivery Semantics}
\begin{proposition}[Feasibility of delivery semantics]
Assume A0, A1, A2 and A5 hold and an effective change occurs ($K_i>0$). Among the three canonical dispositions of A0:
(i)~\texttt{fence}: for any $\varphi,B(\cdot),C(\cdot)$, constraints (C1), (C2) and (C6) hold; failures caused by a failed instance inside the detection window number $\sum_r\lambda_r\,\mathrm{det}$ (summed over bots bound to the failed instance) and are identical for all three dispositions.
(ii)~\texttt{ring}: (C1) and (C3) cannot hold simultaneously.
(iii)~\texttt{sticky}: if the old owner stays alive until the corresponding bots complete migration, (C1), (C3) and (C6) hold with no holding; if it fails at $t_{\mathrm{fail}}$ before bot $r$ migrates, all messages of $r$ from $t_{\mathrm{fail}}$ until re-binding completes fail to be delivered and (C6) is violated.
\end{proposition}

\begin{proof}[Proof sketch; full proof in the supplemental material]
(i) follows from Theorem~1; inside $\mathrm{det}$ the gateway still regards the failed instance as fresh and delivers to it (P2), and the failure is nacked. For (ii), re-binding takes $\Trc>0$ and $\eg$ is monotone locally, so $\eg$ cannot be synchronized with the re-binding window for all arrivals: updating $\eg$ first sends messages to $p'\neq p_r$ which holds no session, letting it lag sends messages to $o_{\eg}(r)\neq p_r=p'$, and never catching up prevents (C3). For (iii), a surviving old instance always holds the session; a failed one leaves messages undelivered until re-binding after some scan round following ring update, an interval strictly larger than $\mathrm{det}$.
\end{proof}

Three qualifications matter. First, Proposition~1 claims uniqueness only inside the canonical set under A0 and jointly over (C1), (C2) and (C6): if instances are guaranteed to survive (pure scale-out, or scale-in with drain-before-remove), sticky forwarding is feasible and cheaper. Second, the cost gap depends on the episode: sticky fails linearly in waiting time under scale-in, failure and churn, while fence pays only detection-window failures. Third, multiple gateways break A2; Theorem~4 restores safety with leases under bounded clock skew.

\begin{proposition}[Threshold structure]
Under cost~\eqref{eq:cost} and the episode model, $C_\pi$ is separable across bots. For bot $r$, continuing to wait $dt$ costs $\lambda_r/\Tdelay\,dt$ while migrating once costs $a_r=\eta\lambda_r\Tint+c_{\mathrm{ctrl}}$, so ``migrate immediately'' beats ``keep waiting'' once elapsed waiting exceeds
\begin{equation}
W_r^{*}=\Tdelay\Big(\eta\Tint+\frac{c_{\mathrm{ctrl}}}{\lambda_r}\Big),\qquad W_r=\min(W_r^{*},\Thold).
\label{eq:W}
\end{equation}
$W_r^{*}$ strictly decreases in $\lambda_r$ ($\partial W_r^{*}/\partial\lambda_r=-c_{\mathrm{ctrl}}\Tdelay/\lambda_r^2<0$) and increases linearly in $\eta,\Tint,c_{\mathrm{ctrl}},\Tdelay$. Graded gating by \eqref{eq:W} is an index policy: among candidates in the same round, higher $\lambda$ gives smaller $W$ and earlier eligibility.
\end{proposition}

Equation~\eqref{eq:W} is a first-order break-even condition that ignores the option value of waiting (the episode may calm down, avoiding migration). Simulation gives empirical optimal thresholds of 0~s for L3 and L2, 80~s for L1 and 100~s for L0, so $W^*$ is a conservative upper bound; full optimal stopping would require estimates of $\mu_r$ and $\nu$. The solution path is layered: Proposition~1 fixes $f=\texttt{fence}$, Theorem~1 gives (C1)--(C2), Theorems~2 and 3 give (C3), Proposition~6 inverts (C4), P7 bounds (C7), Proposition~7 gives the hold-deadline region, Theorem~4 covers multi-gateway safety, and~\eqref{eq:W} with Propositions~4 and 5 yields the gating parameters.

\section{Version Fence and Bounded-Stale Routing Protocol}

\subsection{Bindings, Staleness and Session-Consistent Delivery}
Let epoch $e(t)$ be non-decreasing with increments of exactly 1 per topology change; epoch $e$ determines a unique ring $R_e$ and ownership map $o_e:\mathcal{R}\to\mathcal{P}$.

\begin{definition}[Binding and staleness]
The gateway maintains $\beta_r=(p_r,e_r)$ for each bot $r$, where $p_r$ holds $r$'s session context and $e_r$ is the epoch at which the binding was last verified or established, initially $(o_0(r),0)$. Bot $r$ is \emph{stale} at time $t$ iff $p_r\neq o_{e(t)}(r)$. If $p_r=o_{e(t)}(r)$ but $e_r\neq e(t)$, the binding is \emph{label-outdated only} (mapping unchanged).
\end{definition}

Staleness is ownership change, not epoch change: bots still mapped to the same instance after a change are not stale and must not migrate, which motivates lazy promotion (P2).

\begin{definition}[Session-consistent delivery, misrouting and delivery failure]
A message sent by $r$ is session-consistently delivered if the instance $q$ that processes and acknowledges it holds $r$'s session at processing time; if a non-holder acknowledges it, the message is misrouted (counted in $\Nmis$). If no instance processes it because the bound instance is unavailable, it is a delivery failure (counted in $\Nundel$).
\end{definition}

\begin{definition}[$\Thold$-bounded-stale routing]
A protocol is $\Thold$-bounded-stale if every message is either session-consistently delivered, or explicitly discarded (expired or \texttt{nack}) within $\Thold$ after being sent; no message is held indefinitely or acknowledged by a non-holder of its session.
\end{definition}

\begin{definition}[Convergence time]
Let $t_{\mathrm{stop}}$ be the last topology change. The system converges at time $T$ if for all $t\ge T$, every bot satisfies $p_r=o_{e(t_{\mathrm{stop}})}(r)$, and $\Tconv=\min\{T\ge t_{\mathrm{stop}}\}-t_{\mathrm{stop}}$.
\end{definition}

\subsection{Protocol Rules}
\noindent\textbf{P1 (bind before serving).} On (re-)connection of $r$, the gateway computes $p=o_{\eg}(r)$ from its current snapshot and sends Bind. Only after $p$ confirms that it holds or has restored $r$'s context from $C$ is the binding atomically updated to $(p,\eg)$. Hence the invariant $e_r=\eg\Rightarrow p_r=o_{\eg}(r)$ holds.

\noindent\textbf{P2 (fresh fast path and lazy promotion).} On a message from $r$: if $p_r=o_{\eg}(r)$, deliver directly to $p_r$ carrying $e_r$, first setting $e_r\leftarrow\eg$ if needed, without migrating. The version test and delivery read $\eg$ from the same atomic ring snapshot.

\noindent\textbf{P3 (fence, hold and bounded staleness).} If $p_r\neq o_{\eg}(r)$ with the fence enabled, neither forward along the ring nor stickily; append $m$ to $H_r$ with sequence number, arrival time and deadline $d(m)=t+\Thold$. After $r$ reconnects and completes P1, flush $H_r$ in order to the new instance $p'$, sending \texttt{ack} only after $p'$ confirms processing, and move expired messages out of $H_r$ with \texttt{nack}(expired). A fresh delivery that reaches an unavailable instance is answered with \texttt{nack}(failure), never an \texttt{ack}. When the fence is off, deployment selects \texttt{ring} or \texttt{sticky} as in A0.

\noindent\textbf{P4 (gating scan).} Every $\Tscan$, $M$ scans $\mathrm{St}=\{r:p_r\neq o_e(r)\}$ and, for the eligible subset $\{r:\varphi_r=1\}$, issues at most $B$ epoch-carrying migration commands (oldest stale first); the gateway executes them only if $\eg$ equals the command epoch, otherwise refuses and reports $\eg$. Two gates are used: uniform quiet window $\varphi_1(t)=[t-\tau_{\mathrm{last}}\ge S]$ and graded tolerance $\varphi_2^{(r)}(t)=[t-s_r\ge W_{\lambda_r}]$, with $s_r$ the start of $r$'s current stale interval. Our graded policy takes $\varphi_r=\varphi_1\lor\varphi_2^{(r)}$, optionally intersected with cooldown $[t-m_r\ge\Ccool(\lambda_r)]$.

\noindent\textbf{P5 (epoch-checked delivery and write path).} Session writes carry $(r,\mathrm{epoch},\mathrm{seq})$; instances and shared storage track the largest $(\mathrm{epoch},\mathrm{seq})$ seen, reject lexicographically smaller writes, and reject deliveries carrying an epoch smaller than the one under which they handed off the session. This blocks late old deliveries writing back into a new session and non-holder acknowledgements; P5 is not enforced in our single-gateway prototype (Section~VI).

\noindent\textbf{P6 (optional cooldown) and P7 (backpressure and oldest-drop).} Cooldown forbids migrating $r$ again within $\Ccool(\lambda_r)$. Each queue is capped at $H_{\max}=\min(\lceil Q_{\max}/N\rceil,\lceil\lambda_r\Thold\rceil)$ with global occupancy at most $Q_{\max}$; when full, the oldest message is evicted with \texttt{nack}(expired) and counted in $\Nexp$. Oldest-drop only advances deadlines and changes neither delivery targets nor safety (Theorem~1).

\begin{figure*}[t]
\centering
\includegraphics[width=0.66\textwidth]{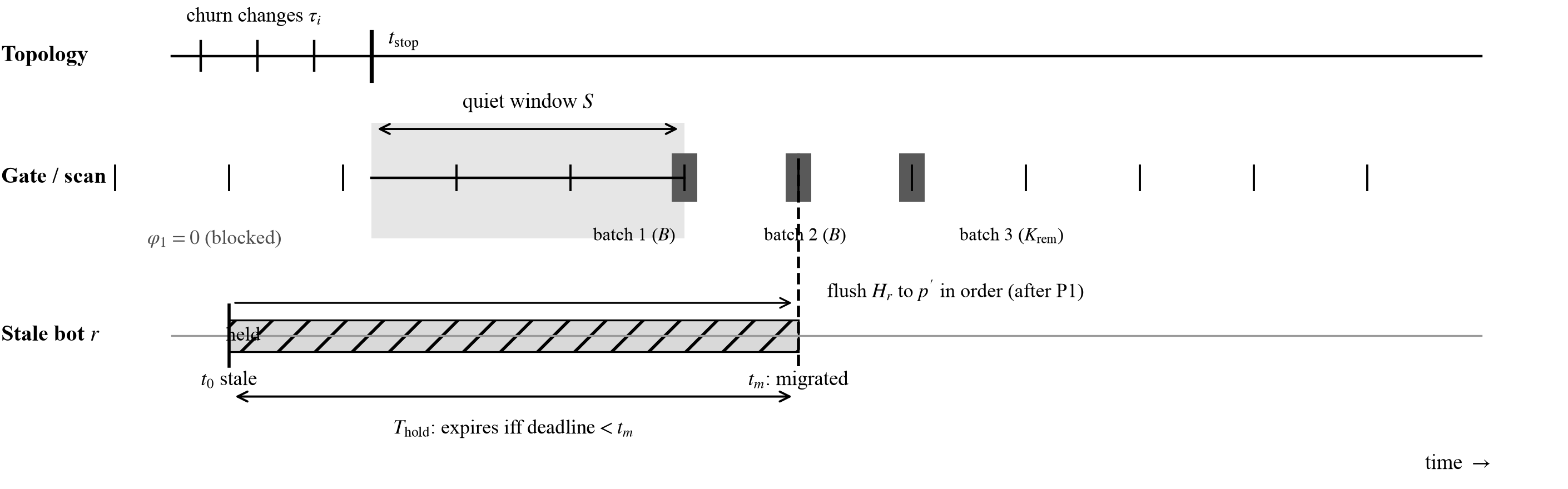}
\caption{Timeline for a stale bot under the graded policy with quiet window $S$: the uniform gate opens at the first round after $S$, batches leave every $\Tscan$, and messages held on $r$ are flushed after re-binding provided $t_m\le$ their deadline ($\Thold$).}
\label{fig:timeline}
\end{figure*}

\subsection{Assumptions}
A1 (ring determinism): $o_e$ is deterministic and identical at all nodes, and $e$ is non-decreasing by 1 per change. A2 (single-writer binding and bind-before-serve): only one gateway maintains $\beta_r$, updating it atomically only after Bind confirmation by an instance that holds or has restored the session; bound sessions are not dropped, and an instance that no longer holds a session rejects its old epoch (P5) and never acknowledges it. A3 (fence enforcement): with the fence on, no bypass delivers on stale bindings. A4 (queue ownership): $H_r$ belongs to its bot and is flushed by the new bound instance after re-binding; queued messages never change bot or instance. A5 (scan fairness and reconnect success): each allowed round migrates $\min(B,|\mathrm{St}|)$ distinct eligible stale bots, and each notified bot reconnects and completes P1 in finite time. Theorem~1 uses A1--A4; Theorems~2 and 3 also need A5. ``Single writer'' equals a single gateway; Section~IV-F removes this restriction.

\subsection{Safety}
\begin{theorem}[Safety and bounded staleness]
If P1--P4 and A1--A4 hold and the fence is enabled, then for any topology change sequence (including zero inter-change gaps, arbitrary churn and rollback) and any arrival process: (a)~no message is acknowledged by a non-holder, i.e., $\Nmis=0$; (b)~every message is session-consistently delivered, explicitly discarded via \texttt{nack} (including a delivery failure inside the detection window), or expired within $\Thold$ of sending; i.e., the protocol is $\Thold$-bounded-stale.
\end{theorem}

\begin{proof}[Proof sketch; full proof in the supplemental material]
Induct over system events maintaining: I1 the bound instance holds the session (or is failed); I2 every \texttt{Deliver} targets the current binding instance; I3 every sent message is in exactly one of delivered (acked), waiting in $H_r$ for at most $\Thold$, expired, or failed-and-nacked; I4 no non-holder acknowledges. P1 preserves I1; topology changes preserve I1--I4; P2 delivers only when $p_r=o_{\eg}(r)$ or to a dead instance that cannot ack; P3 routes non-fresh traffic into $H_r$ and nacks unavailable targets; flush after P1 delivers to $p'$ with confirmation and nacks expired items; P3/P7 expiry only moves messages to the expired state. I1, I2 and I4 exclude acks by non-holders; I3 gives delivery, discard or expiry within $\Thold$.
\end{proof}

\emph{Remark 1 (lagging gateway ring view).} Theorem~1 tests only $p_r=o_{\eg}(r)$, not $\eg=e(t)$. A lagging $\eg$ may treat a genuinely stale binding as fresh and deliver to $p_r$, but $p_r$ still holds the session (I1), so correctness is unaffected and only route consistency is delayed; this tolerance relies on the single writer.

\emph{Remark 2 (residual failures).} Between instance failure and ring update ($\mathrm{det}$), the gateway still sees a fresh binding to a dead instance and P2 deliveries fail; expected failures are $\sum_r\lambda_r\mathrm{det}$ over affected bots, are nacked, and hit all three dispositions identically. Asynchronous write-back from stale in-flight deliveries is blocked only if P5 is enforced.

\begin{corollary}[Bounded holding and expiry bound]
Let bot $r$ stay continuously stale for duration $D_r$ with arrival rate $\lambda_r$. Under Theorem~1: (i)~each message arriving in this interval incurs extra latency at most $\min(D_r,\Thold)$; (ii)~expected expiries are $\lambda_r\mathbb{E}[(D_r-\Thold)^{+}]$, and latency and expiries are non-decreasing in $D_r$.
\end{corollary}

\subsection{Liveness}
\begin{theorem}[Convergence time]
Suppose the topology is static after $t_{\mathrm{stop}}$ with epoch $e^*$ and ownership $o^*=o_{e^*}$, and let $K=|\{r:p_r(t_{\mathrm{stop}}^{+})\neq o^*(r)\}|$. Under A1, A5, uniform quiet window $S$, batch cap $B\ge1$ and no cooldown, with rounds at integer multiples of $\Tscan$, the first allowed round is $T_1=\lceil(t_{\mathrm{stop}}+S)/\Tscan\rceil\Tscan$ and $T'_1=T_1-t_{\mathrm{stop}}\in[S,S+\Tscan)$. Then $\Tconv=0$ if $K=0$, and for $K\ge1$,
\begin{equation}
\Tconv=T'_1+\big(\lceil K/B\rceil-1\big)\Tscan .
\label{eq:conv}
\end{equation}
This is exact: no schedule starting no earlier than $T_1$ needs fewer than $\lceil K/B\rceil$ rounds.
\end{theorem}

\begin{proof}[Proof sketch]
After $t_{\mathrm{stop}}$ the gate $\varphi_1$ holds from round $T_1$ onward, and no new bot becomes stale, so $|\mathrm{St}|$ drops by $\min(B,|\mathrm{St}|)$ per allowed round to $\max(0,K-kB)$ after $k$ rounds; it empties after $k^*=\lceil K/B\rceil$ rounds, at $T_1+(k^*-1)\Tscan$. Conversely migrating $K$ bots at $B$ per round cannot finish in fewer than $k^*$ rounds.
\end{proof}

With re-binding duration $\Trc$ actual convergence adds at most $\Trc$, and retaining cooldown adds at most $\Ccool$; Fig.~\ref{fig:timeline} illustrates the round counting.

\begin{corollary}[Quiet window versus convergence]
$T'_1$ grows stepwise-linearly in $S$ (one $\Tscan$ increment per $\Tscan$ added to $S$): larger $S$ suppresses ineffective migrations during churn but linearly delays genuine convergence. For $K=0$, $\Tconv=0$; for $K\le B$, $\Tconv=T'_1$.
\end{corollary}

\begin{theorem}[Bounded staleness under sustained churn]
Add graded tolerance to the gate ($\varphi_r=\varphi_1\lor\varphi_2^{(r)}$) with $W_r\le\Thold$, no cooldown and $B\ge1$. If bot $r$ becomes stale at $t_0$ and stays stale, it is migrated by
$t^*\le t_0+W_r+(\lceil K_0/B\rceil+1)\Tscan$,
where $K_0$ is the number of bots whose stale start times satisfy $s_{r'}\le t_0$. Hence each bot's continuous stale duration is bounded by $W_r+(\lceil K_0/B\rceil+1)\Tscan$ even if churn never lets $S$ be satisfied.
\end{theorem}

\begin{proof}[Proof sketch]
After $t_0+W_r$, $r$ satisfies $\varphi_2^{(r)}$ and stays eligible. Whenever $r$ is eligible but unselected, at least $B$ selected bots are ahead of it in the oldest-stale order; all of them have stale start times $\le t_0$ and therefore lie in $\mathrm{St}_0=\{r':s_{r'}\le t_0\}$. Each such round removes at least $B$ bots from $\mathrm{St}_0$; after at most $\lceil K_0/B\rceil$ such rounds only $r$ remains from $\mathrm{St}_0$ and it is selected. Adding at most $\Tscan$ to reach the first round after $t_0+W_r$ gives $t^*\le t_0+W_r+(\lceil K_0/B\rceil+1)\Tscan$.
\end{proof}

The bound is conservative ($K_0$ can be $O(N)$); Section~VI-F reports direct measurements (no violation, worst ratio 0.71 at $B=58$).

\subsection{Scope and Multi-Gateway Lease Extension}
Four boundaries apply. First, $\Nmis=0$ means zero misrouting, not zero loss: messages held beyond $\Thold$ are explicitly expired or nacked (Corollary~1)---bounded staleness rather than losslessness. Second, P5 is not enforced in the prototype, so asynchronous write-back from stale in-flight deliveries is not covered by the measurements. Third, if the ring version advances for non-topology reasons, the protocol still applies but $K$ in~\eqref{eq:conv} must be recomputed from actual ownership changes. Fourth, cost parameters are calibrated assumptions, and Section~IV-F removes the single-gateway assumption with a lease extension whose data path is not implemented.

For multi-replica gateways, replace the binding's writer identity by a lease record $\ell_r=(\mathrm{holder},\mathrm{epoch},T_{\mathrm{rec}})$ in a linearizable store, with $T_{\mathrm{rec}}$ the grantor's local time at grant plus lease duration $\Llease$. Clock $\ell_g(t)$ of gateway $g$ satisfies $|\ell_g(t)-t|\le\Delta$ and rate in $[1-\rho,1+\rho]$ (G2). \textbf{G1 (acquisition):} $g$ acquires $\ell_r$ by compare-and-set at $T_{\mathrm{rec}}=\ell_g(t)+\Llease$, incrementing the epoch, only if $\ell_g(t)>T_{\mathrm{rec}}^{\mathrm{old}}+\Gguard$ with $\Gguard=2\Delta+\rho(\Llease+2\Delta)/(1-\rho)$ (G4). \textbf{G3 (lease-scoped service):} a gateway binds, delivers, flushes $H_r$ or accepts writes for $r$ only while it holds the record and $\ell_g(t)\le T_{\mathrm{rec}}$; every delivery and write carries the lease epoch and is rejected if smaller (P5). \textbf{G5 (handoff):} a client reconnecting to a non-holder waits; the new gateway neither binds nor forwards until acquisition, queues messages (or nacks), then executes P1 and flushes in order.

\begin{theorem}[Multi-gateway lease safety]
Under G1--G5, A1, A3 and P1--P3: (i)~at any real time at most one gateway holds a valid lease for $r$; (ii)~no message is acknowledged by a non-holder, i.e., $\Nmis=0$; (iii)~a client reconnecting to another gateway while the old holder is alive completes re-binding within $\Llease+\Gguard+2\Delta+\Tscan+\Trc$, so if $\Thold\ge\Llease+\Gguard+2\Delta+\Tscan+\Trc$, every message is delivered or explicitly discarded within $\Thold$.
\end{theorem}

\begin{proof}[Proof sketch; full proof in the supplemental material]
Let $t_0$ be the last grant, so $T_{\mathrm{rec}}=\ell_{\mathrm{old}}(t_0)+\Llease\ge t_0-\Delta+\Llease$. The old holder serves while $\ell_{\mathrm{old}}(t)\le T_{\mathrm{rec}}$ and its clock advances at rate at least $1-\rho$, so validity ends by $t_{\mathrm{end}}\le t_0+\Llease/(1-\rho)$. The acquirer needs $\ell_{\mathrm{new}}(t)>T_{\mathrm{rec}}+\Gguard\ge t_0-\Delta+\Llease+\Gguard$ and $\ell_{\mathrm{new}}(t)\le t+\Delta$, hence $t_{\mathrm{acq}}>t_0+\Llease+\Gguard-2\Delta\ge t_{\mathrm{end}}$ because $\Gguard\ge2\Delta+\rho\Llease/(1-\rho)$. This excludes overlap. With a unique valid holder, G3 and A3 fence every delivery and P1 binds only to the holding instance, giving (ii). For (iii) the rule holds at $t=T_{\mathrm{rec}}+\Gguard+\Delta\le t_0+\Llease+\Gguard+2\Delta$; adding at most $\Tscan$ for the next round and $\Trc$ for re-binding bounds the wait, after which P3 flushes in order and expiry covers longer waits.
\end{proof}

With $\Llease=30$~s, $\Delta=50$~ms and $\rho=10^{-4}$, $\Gguard=0.113$~s, the wait bound is $30.21$~s and $\Thold\ge60.2$~s (validated in Section~VI-F); cross-gateway queue transfer and the P5 data path remain unimplemented.

\section{Cost Bounds and Gating Parameter Derivation}
With the fence on, the problem reduces to choosing $(\varphi,B,C)$. Under cost~\eqref{eq:cost} we derive four gating parameters and the feasible condition for the hold deadline, then give the control-plane and gateway procedures.

\subsection{Tolerance Cap $W_l$: Break-Even Between Waiting and Migration}
\begin{proposition}[Cost bounds of blocking and tolerance cap]
Under cost~\eqref{eq:cost}: (1)~for a bot whose continuous stale interval has length $D_r$, holding-delay cost and expiry cost are $(\lambda_r/\Tdelay)\mathbb{E}[\min(D_r,\Thold)]$ and $\lambda_r\mathbb{E}[(D_r-\Thold)^{+}]$, both non-decreasing in $D_r$; (2)~the marginal waiting rate $\lambda_l/\Tdelay$ equals migration cost $a_l$ at $W_l^*$ given by~\eqref{eq:W}, with $W_l^*$ strictly decreasing in $\lambda_l$ (21.9, 30.9, 138.9, 6018.9~s for L3--L0, L0 truncated to 300~s); (3)~with $S$ as the only parameter, cost is U-shaped in $S$, consisting of a migration term decreasing in $S$ and a hold/expiry term increasing in $S$.
\end{proposition}
Parts (1)--(2) follow by marginal balancing (supplement). The minimum in (3) depends on cost weights, batch cap and episode distribution: at $N=1{,}000$, $B=58$, the best uniform window in 40 runs is $S=20$~s (169.0) against 230.8 for $S=90$~s; at $B=300$ it is again 20~s (117.7) with 158.9 at $S=0$. These are numerical observations, not theorems.

\subsection{Quiet Window $S^{*}(\varepsilon)$: Inverting the False-Quiet Budget}
A uniform window fails in two ways: too small, it mistakes an unfinished episode for stability and causes ineffective migrations at cost $a_l$; too large, convergence and holding grow linearly (Corollary~2).

\begin{proposition}[Quiet window]
Let $D\sim\mathrm{Exp}(\mu_r)$ and intra-episode changes be Poisson of rate $\nu$. Starting from a change, let $x=e^{-(\mu_r+\nu)S}$ and $r_{\mu}=\mu_r/(\mu_r+\nu)$. The probability of ``no event for $S$ seconds'' is $x+r_{\mu}(1-x)$, while ``no event for $S$ seconds yet more changes follow'' has probability $x(1-r_{\mu})$. Hence the conditional false-quiet probability is
\begin{equation}
\begin{aligned}
p_{\mathrm{false}}(S)&=\frac{(1-r_{\mu})x}{x+r_{\mu}(1-x)},\\
S^{*}(\varepsilon)&=\frac{1}{\mu_r+\nu}\ln\frac{(1-\varepsilon)(1-r_{\mu})}{\varepsilon r_{\mu}} .
\end{aligned}
\label{eq:S}
\end{equation}
\end{proposition}

By memorylessness of competing exponentials (supplement), setting $p_{\mathrm{false}}(S^*)=\varepsilon$ yields the second expression, which decreases in $\varepsilon$. At $\varepsilon=0.1$, $\mu_r=1/120~\mathrm{s}^{-1}$, $\nu=0.03~\mathrm{s}^{-1}$, $S^*=90.7$~s ($131.8$~s at $\mu_r=1/300$); at $\varepsilon=0.05$ and $0.2$, $S^*$ is 110.2 and 69.6~s. Section~VI-D validates~\eqref{eq:S} on 6{,}000 random episodes.

\subsection{Cooldown $\Ccool(\lambda)$: Extra Cost Bound for Re-Migration}
After migration at $t_0$, residual episode length is exponential with mean 120~s and ownership changes arrive at rate $\nu$. Re-migration can occur only at $t_0+C,t_0+2C,\ldots$; re-staling within an interval $C$ has probability $p=1-e^{-\nu C}$, and the expected re-migration count in the same episode is $\mathbb{E}[M]=p/(e^{\mu_r C}-1)$.

\begin{proposition}[Cooldown]
Imposing $a_l\mathbb{E}[M]\le\varepsilon$ (expected extra re-migration budget per episode) and bounding $p\le1$ gives
\begin{equation}
\Ccool(\lambda_l)=\frac{1}{\mu_r}\ln\Big(1+\frac{a_l}{\varepsilon}\Big),\qquad a_l=\eta\lambda_l\Tint+c_{\mathrm{ctrl}} .
\label{eq:Ccool}
\end{equation}
\end{proposition}

Equation~\eqref{eq:Ccool} grows logarithmically in $\lambda$ and falls in $\varepsilon$; the exact root of $a_l(1-e^{-\nu C})/(e^{\mu_r C}-1)=\varepsilon$ differs by less than 0.2\,\%. At $\varepsilon=0.02$, $\mu_r=1/120~\mathrm{s}^{-1}$, $\nu=0.03~\mathrm{s}^{-1}$, L0--L3 values are 215.3, 229.8, 315.6, 434.9~s (versus fixed 120/240/360/600~s), and Monte Carlo over $4\times10^{5}$ episodes gives $\mathbb{E}[M]=0.1562,0.1556,0.0679,0.0236$ against predicted $0.1564,0.1564,0.0683,0.0241$. $W_l$ decreasing and $\Ccool$ increasing in $\lambda$ govern two different decisions (when to migrate, when to re-migrate).

\subsection{Batch Cap $\Bmax$: P95 Constraint on Control-Plane Write Delay}
A batch of $B$ migration commands yields write arrival rate $\lambda_w=wB/\Tscan$ ($w$ writes per migration) with exponential service of mean $1/\mu_w$. Utilization is $\rho=B/B_{\mathrm{sat}}$ with $B_{\mathrm{sat}}=\mu_w\Tscan/w$. The M/M/1 P95 delay is $t_{95}(B)=\ln(20\rho)/[\mu_w(1-\rho)]$.

\begin{proposition}[Batch cap]
Inverting $t_{95}(B)\le\tau_w$ gives
\begin{equation}
\Bmax=\frac{B_{\mathrm{sat}}}{A}W\!\Big(\frac{Ae^{A}}{20}\Big),\qquad A=\mu_w\tau_w ,
\label{eq:Bmax}
\end{equation}
where $W(\cdot)$ is the principal branch of the Lambert $W$ function.
\end{proposition}

Two measured anchors calibrate~\eqref{eq:Bmax}: overload at $B=200$ gives $B_{\mathrm{sat}}=200$, and P95 129~ms at $B=50$ gives $\mu_w=16.6$ writes/s. Back-substitution gives $t_{95}=46,129,149,277$~ms for $B=20,50,58,100$, while $B=300$ overloads; $\tau_w=150$~ms yields $\Bmax=58$ and 130~ms yields 50. A Lindley simulation ($5\times10^{5}$ requests) gives 127.6~ms at $B=50$ (formula 128.8) and 146.8~ms at $B=58$ (formula 148.6). Comparisons use $B\le58$; larger values are over-budget references.

\subsection{Feasible Hold Deadline $\Thold$}
The deadline must cover not just one message's patience but the waiting time of the \emph{last} bot migrated.

\begin{proposition}[Feasible condition on $\Thold$]
Under Theorem~2 (uniform quiet window $S$, batch $B$), the last batch is migrated at $\Tconv$, and ignoring $\Trc$ no message expires iff $\Thold\ge\Tconv$. Since $T'_1\in[S,S+\Tscan)$, convergence lies in $[S+(\lceil K/B\rceil-1)\Tscan,\ S+\lceil K/B\rceil\Tscan)$: for $N=1{,}000$, $B=58$ ($K=317$, $\lceil K/B\rceil=6$) it is in $[240,270)$~s, so 210~s is insufficient. The conditions are
\begin{equation}
\begin{aligned}
\text{sufficient: }\quad &\Thold\ge S+\Tscan+\big(\lceil K/B\rceil-1\big)\Tscan ,\\
\text{necessary: }\quad &\Thold\ge S+\big(\lceil K/B\rceil-1\big)\Tscan .
\end{aligned}
\label{eq:Thold}
\end{equation}
\end{proposition}

For graded tolerance we also need $\max_l W_l+\Tscan\le\Thold$, or the lowest-activity class expires before satisfying $\varphi_2$. Since a stale bot's earliest message is flushed only when that bot migrates, maximum holding equals the last batch's wait $\Tconv$. Table~\ref{tab:feas} gives the feasible region at $B\le58$, $S=90$~s, $K\approx0.32N$.

\begin{table}[t]
\caption{Feasible Hold Deadline ($B\le58$, $S=90$~s, $K\approx0.32N$)}
\label{tab:feas}
\centering\footnotesize
\begin{tabular}{@{}rrrrr@{}}
\hline
$N$ & $K$ & \shortstack{Min.\ $\Thold$\\at $B{=}58$ (s)} & \shortstack{Min.\ $B$\\at $\Thold{=}300$} & \shortstack{Feasible\\at 300~s?} \\
\hline
1{,}000 & 317 & 240 & 40 & Yes \\
5{,}000 & 1{,}663 & 930 & 208 & No ($B>B_{\max}$) \\
20{,}000 & 6{,}626 & 3{,}510 & 829 & No ($B>B_{\max}$) \\
\hline
\end{tabular}
\end{table}

Required $\Thold$ grows linearly in $N/B$: under a fixed write budget, serviceable scale is jointly limited by hold deadline and queue memory---the fundamental scale boundary of the scheme.

\subsection{Algorithms}
Algorithm~1 runs on $M$ at every $t_k=k\Tscan$ (P4 with P6) and Algorithm~2 on $G$ (P2, P3, P7 and expiry). Each step of Algorithm~1 is $O(|\mathrm{St}|)$ per round, and causality holds because decisions use only $\mathrm{St}(t_k)$, $\tau_{\mathrm{last}}$, $s_r$, $m_r$ and the current epoch. The derived settings replace lookup tables for $S$ (30--90~s) and cooldown tiers (120/240/360/600~s), and $\Bmax$ replaces unconstrained batching.

\begin{algorithm}[t]
\caption{Control-plane scan round at $t_k=k\Tscan$}
\label{alg:cp}
\footnotesize
\begin{algorithmic}[1]
\Require stale view $\mathrm{St}(t_k)=\{(r,s_r,\ell_r)\}$ sorted by $s_r$; $S$, $W_l$, $\Ccool$; $B\le\Bmax$; $\tau_{\mathrm{last}}$; $m_r$
\Ensure list $M_k$, $|M_k|\le B$
\If{$t_k-\tau_{\mathrm{last}}\ge S$}
  \State $M\leftarrow\mathrm{St}(t_k)$ \Comment{$\varphi_1$ open}
\Else
  \State $M\leftarrow\{x\in\mathrm{St}(t_k): t_k-s_x\ge W_{\ell_x}\}$
  \State $M\leftarrow\{x\in M: t_k-m_x\ge \Ccool(\ell_x)\}$
\EndIf
\State $M_k\leftarrow$ first $B$ of $M$ (oldest $s_x$ first)
\If{$M_k=\emptyset$} \State \Return \EndIf
\State Send $\textsc{Migrate}(M_k,e(t_k))$ to $G$
\State If $G$ reports epoch mismatch, drop the round and store reported $\eg$
\State On $G$: skip each bot if $\eg$ differs or $r$ fresh; else P1 and flush; set $m_r\leftarrow t_k$
\end{algorithmic}
\end{algorithm}

\begin{algorithm}[t]
\caption{Gateway message handling (P2/P3/P7)}
\label{alg:gw}
\footnotesize
\begin{algorithmic}[1]
\Require message $m(r,\mathrm{seq},ts)$; binding $\beta_r=(p_r,e_r)$; snapshot $\eg$
\State $O\leftarrow o_{\eg}(r)$ (read $O$ and $\eg$ from one atomic snapshot)
\If{$p_r=O$} \Comment{P2 fresh fast path}
  \State if $e_r\neq\eg$ set $e_r\leftarrow\eg$ (lazy promotion)
  \State \textsc{Deliver}$(p_r,r,\mathrm{seq},e_r)$; \texttt{ack}$(ts)$ on success, else count failure and \texttt{nack}
\Else \Comment{P3 fence and hold}
  \If{$|H_r|\ge H_{\max}$} evict earliest message in $H_r$, \texttt{nack}(expired), increment $\Nexp$ \EndIf
  \State $H_r.\mathrm{append}((\mathrm{seq},ts,\mathrm{deadline}=ts+\Thold))$
\EndIf
\Statex \textbf{Periodic (every 100 ms):} evict items with $\mathrm{deadline}<\mathrm{now}$ from all $H_r$ with \texttt{nack}(expired); on P1 completion flush $H_r$ in order to new $p'$ and \texttt{ack} per item.
\end{algorithmic}
\end{algorithm}

\section{Evaluation and Analysis}

\subsection{Setup}
We use three testbeds whose numbers are never mixed in a table: (a)~a Python discrete-event simulator ($N=1{,}000$--$100{,}000$ bots, 128-virtual-node consistent-hash ring, 30~s scan period) for delivery semantics, convergence counting, cost and formula validation; (b)~an exhaustive state-space checker for Theorem~1; and (c)~a containerized prototype on local Docker (4-core, 5~GB VM; seven containers: control plane reusing the production ring implementation, a gateway terminating real WebSockets with fence and hold deadline, three plugin instances restoring sessions from shared storage, storage, and 1{,}000 real WebSocket clients) with compressed time constants---a controlled single-host testbed, not a production control plane. Four targeted checks complete the evaluation: the 27-cell weight sweep at 40 repetitions on the Table~\ref{tab:batch} ensemble, expiry reweighting, per-bot tracking against Theorem~3, and the lease clock rule of Theorem~4 on an abstract automaton.

Unless stated otherwise: $\eta=0.3$, $\Tint=1.05$~s, $c_{\mathrm{ctrl}}=0.1$, $\Tdelay=60$~s, $\Thold=300$~s, $\Tscan=30$~s, $w_u=1$, $B=58=\Bmax$, L0--L3 rates $0.001,0.05,0.5,2.0$~msg/s with proportions 50/30/15/5, and $\alpha_m=0$. Every $B=300$ result violates (C4) and is a reference only. Instances joining or leaving change $\mathcal{P}$ immediately; an exiting instance fails at once and $M$ updates the ring after $\mathrm{det}$.

\subsection{Delivery Semantics}
We compare fence ($S=90$~s plus graded tolerance), sticky, ring and lazy reconnect (no control-plane migration; the client reconnects when it next sends), the latter three sharing gating and fence settings with fence. Episodes: scale-out (add one instance at 60~s), scale-in (remove one at 60~s, $\mathrm{det}=0$ or 15~s), node failure (one fails at 60~s, $\mathrm{det}=30$~s) and 45-s churn (40 alternating changes over 30--1800~s), with 20 repetitions for single events and 10 for churn.

Table~\ref{tab:single} confirms Proposition~1. Scale-out involves no failure, so sticky and lazy reconnect incur zero misroutes and cost 52.8 and 0 versus 106.3 for fence (the live-old-instance regime), while ring misroutes 3{,}212.9 messages---exactly those sticky serves from the surviving instance. Under scale-in and failure sticky incurs 5{,}362.1--8{,}024.7 failures (ring's misroutes plus detection-window failures), whereas fence fails only inside the detection window (0, 1{,}331.3 and 2{,}662.6 at $\mathrm{det}=0,15,30$~s) and is never costlier than sticky in a failing scenario. Lazy reconnect (omitted from the table) incurs zero misroutes everywhere and costs 0, 371.9, 1{,}702.4 and 3{,}032.9 in the four rows, all as failures. All policies except lazy converge identically per scenario (210, 270, 298 and 300~s; lazy never converges).

\begin{table}[t]
\caption{Delivery Semantics Under Single Topology Changes ($N=1{,}000$, $B=58$, 20-run means; ``Undel.'' $=$ delivery failures)}
\label{tab:single}
\centering\scriptsize
\setlength{\tabcolsep}{3pt}
\begin{tabular}{@{}llrrrr@{}}
\hline
Episode & Semantics & Misr. & Undel. & Exp. & Cost \\
\hline
Scale-out & Fence & 0 & 0 & 0 & 106.3 \\
 & Sticky & 0 & 0 & 0 & 52.8 \\
 & Ring & 3{,}212.9 & 0 & 0 & 3{,}265.7 \\
Scale-in, det${=}0$ & Fence & 0 & 0 & 0 & 163.5 \\
 & Sticky & 0 & 5{,}362.1 & 0 & 5{,}436.2 \\
 & Ring & 5{,}362.1 & 0 & 0 & 5{,}436.2 \\
Scale-in, det${=}15$s & Fence & 0 & 1{,}331.3 & 0 & 1{,}503.9 \\
 & Sticky & 0 & 7{,}238.2 & 0 & 7{,}312.4 \\
 & Ring & 5{,}906.9 & 1{,}331.3 & 0 & 7{,}312.4 \\
Failure, det${=}30$s & Fence & 0 & 2{,}662.6 & 0 & 2{,}826.2 \\
 & Sticky & 0 & 8{,}024.7 & 0 & 8{,}098.8 \\
 & Ring & 5{,}362.1 & 2{,}662.6 & 0 & 8{,}098.8 \\
\hline
\end{tabular}
\end{table}

Under 45-s churn at $\mathrm{det}=0$ (10-run means), ring causes 60{,}620.3 misroutes and sticky 32{,}760.0 failures (plus 27{,}860.3 stale services), whereas fence has neither and costs 1{,}036.9 against sticky's 32{,}786.6, ring's 60{,}646.9 and lazy's 2{,}572.2. Fence failures grow as $\sum\lambda_r\mathrm{det}$ (10{,}920.0 at 15~s, 36{,}138.8 at 30~s)---the component common to all semantics (Remark~2)---yet fence is cheapest at every $\mathrm{det}$; costs at $\mathrm{det}=0,15,30$~s are 1{,}036.9 / 11{,}923.6 / 36{,}704.7 for fence, 32{,}786.6 / 32{,}786.6 / 56{,}531.3 for sticky, 60{,}646.9 / 69{,}569.7 / 67{,}040.4 for ring and 2{,}572.2 / 22{,}216.6 / 41{,}626.4 for lazy. Sweeping $\nu$ at $B=50$ moves ring's misroutes from about 45k to 65k, while fence expires at most 4.3 messages.

\subsection{State-Space Checking and Convergence Counting}
For the abstract model with 3 bots, 3 instances (7 non-empty subsets), epochs up to 3 (399 topology-sequence prefixes), lagging gateway ring views and arbitrary interleaving of change, sync, send, migration command, flush on rollback and expiry, the full protocol has 71{,}241 reachable states and 453{,}268 transitions: neither misrouting nor ineffective migration is reachable, and every state reaches convergence. Turning the fence off makes misrouting reachable in 3 steps (15{,}406 states, 73{,}788 transitions); breaking A2 while keeping the fence makes it reachable in 4 steps; ``migrate on epoch mismatch'' stays safe but creates an ineffective migration in 3 steps (73{,}809 states, 489{,}925 transitions). The check omits timers and deadlines.

Varying $N\in\{1{,}000,5{,}000\}$, $S\in\{30,60,90\}$~s and $B\in\{20,50,100\}$ (18 configurations, one instance added at 60~s, $\Thold=300$~s), measured convergence equals \eqref{eq:conv} in all 18 cases ($K=317$ at $N=1{,}000$, $1{,}663$ at $N=5{,}000$). Expiry follows feasibility: at $N=1{,}000$ only $B=20$ expires (1{,}567, 2{,}401, 3{,}301 messages for $S=30,60,90$~s), while at $N=5{,}000$ all nine expire as convergence ranges from 510~s ($S=30$, $B=100$) to 2{,}580~s ($S=90$, $B=20$).

\subsection{Batch-Aligned Comparison and Sensitivity}
\begin{figure}[t]
\centering
\includegraphics[width=0.93\columnwidth]{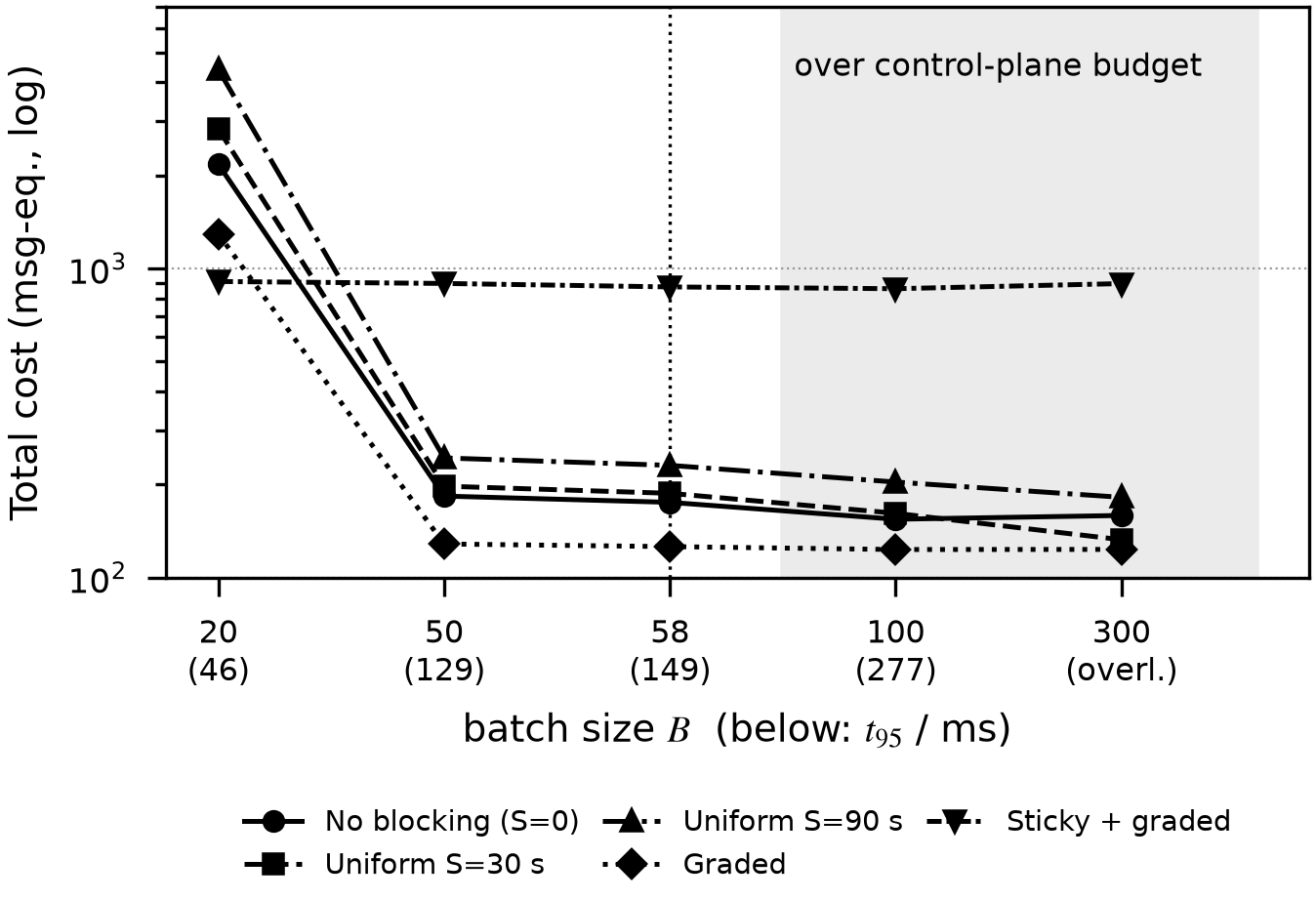}
\caption{Total cost versus batch size; shaded region and dotted line mark $B>58$ over the control-plane budget. Graded tolerance is lowest within budget and loses its edge only at over-budget batches.}
\label{fig:batch}
\end{figure}

The workload is churn ($D$ mean 120~s, $\nu=0.03$~s$^{-1}$, 1200~s window), $N=1{,}000$, 40 repetitions, $B\in\{20,50,58,100,300\}$. At the feasible cap $B=58$ (Table~\ref{tab:batch}, Fig.~\ref{fig:batch}), graded tolerance costs 126.0---45.4\,\% below same-window blocking ($S=90$~s, 230.8), 25.4\,\% below the best uniform window ($S=20$~s, 169.0) and 28.1\,\% below no blocking ($S=0$, 175.2)---with mean convergence 185~s (207 and 145~s). At $B=300$ batches are no longer the bottleneck and the edge disappears; at $B=20$ the last batch waits 540~s beyond $\Thold$ and expiry explodes (1{,}123.9 for graded), as~\eqref{eq:Thold} predicts. Sticky plus graded costs 860.3--907.8, the gap being failures when instances leave. At $N=5{,}000$ all strategies expire under $B\le58$ (graded 34{,}480 messages).

\begin{table}[t]
\caption{Strategy Comparison Across Batch Sizes ($N=1{,}000$, 40-run means; costs include failures)}
\label{tab:batch}
\centering\scriptsize
\setlength{\tabcolsep}{2.6pt}
\begin{tabular}{@{}rrrrrrrr@{}}
\hline
$B$ & $t_{95}$(ms) & $S{=}0$ & $S{=}30$ & $S{=}90$ & Graded & Sticky+G & Conv.\ (s) \\
\hline
20 & 46 & 2{,}172.6 & 2{,}827.8 & 4{,}404.3 & \textbf{1{,}294.0} & 907.8 & 398 \\
50 & 129 & 183.6 & 197.7 & 243.9 & \textbf{128.5} & 894.7 & 202 \\
58 & 149 & 175.2 & 187.4 & 230.8 & \textbf{126.0} & 871.8 & 185 \\
100* & 277 & 154.5 & 161.5 & 203.8 & 123.3 & 860.3 & 138 \\
300* & overl. & 158.9 & 132.6 & 181.9 & 123.4 & 893.8 & 93 \\
\hline
\multicolumn{8}{@{}l}{*Exceeds $\Bmax=58$ ($\tau_w=150$~ms); Graded uses $S=90$~s; Conv.\ is for graded.} \\
\end{tabular}
\end{table}

\noindent\textbf{Weight sensitivity.} Across 27 settings ($\eta,c_{\mathrm{ctrl}},\Tdelay$ at 0.5, 1 and 1.5 times baseline, $W_l$ recomputed, eight windows plus graded, 40 repetitions on the Table~\ref{tab:batch} ensemble): at $B=58$ the best uniform window is $S=20$~s in 21 cells and $S=0$ in 6, and graded beats it in all 27 cells by 8.6--39.3\,\% (22.9--61.1\,\% versus same-window blocking at $S=90$~s). At $B=300$ the best uniform is $S=20$~s in all 27 cells; graded wins in 8 and loses by at most 15.3\,\% (baseline 123.4 versus 117.7, $+4.9\,\%$), while saving 11.0--53.0\,\% versus same-window blocking. Across six episode dynamics ($\mu_r\in\{120,600\}$~s, $\nu\in\{0.01,0.03,0.05\}$~s$^{-1}$, 40 repetitions) graded wins all six at $B=58$ by 6.2--26.2\,\%. The ranking is robust inside the feasible region and breaks outside it.

\noindent\textbf{Expiry weight.} Recomputing cost with expiry weight $w_{\exp}\in\{0,1,3,10\}$ leaves the ranking unchanged at $B=58$ and $B=300$, where no message expires in either the best uniform or the graded runs (zero in all 27 cells). Expiry matters at small feasible batches: at $B=20$ and $w_{\exp}=0$ the best uniform is $S=20$~s (256.2) versus graded 170.1 (33.6\,\% less), while for $w_{\exp}\ge1$ the best moves to $S=0$ and graded's advantage grows to 40.4--41.2\,\%; at $B=50$ the best is $S=20$~s (179.2) versus graded 128.5 (28.3\,\% less) for every weight.

Queue occupancy explains why the ranking breaks outside budget. At $B=58$, $\alpha_m=1$ makes the memory term 6--10 times the holding-delay term and preserves the ranking (graded 577, no blocking 1{,}208, $S=30$~s 1{,}766, $S=90$~s 3{,}323), whereas at $B=300$ no blocking (273) beats graded (452); because $\alpha_m$ is uncalibrated we report $\alpha_m=0$ and treat memory via (C7). Peak queue length scales linearly in $N$ and activity (supplement Table~S1): a scale-out at $N=1{,}000$ peaks at 5{,}459 messages (1.3~MiB at 256~B), 347{,}119 at $N=20{,}000$, a full replacement at $N=100{,}000$ reaches 5{,}690{,}229 (1{,}389~MiB), and an all-L3 replacement reaches 59{,}721{,}600 (14{,}585~MiB), exceeding any single-gateway budget and requiring P7 backpressure. Supplement Table~S2 lists per-policy composition ($\int Q\,dt=135{,}165$ for graded versus 927{,}717 for $S=90$~s).

Numerical checks agree with simulation. The false-quiet closed form~\eqref{eq:S} matches measured probability within 0.01 over 6{,}000 random episodes and 7 values of $S$ (at $\mu_r=1/120$, $S=90$~s: 0.093 versus 0.103; at $\mu_r=1/300$, $S=150$~s: 0.060 versus 0.057), and empirical optimal thresholds of 0~s (L3, L2), 80~s (L1) and 100~s (L0) confirm $W_l^*$ as a conservative upper bound.

\subsection{Hold-Deadline Feasibility and Scale Extrapolation}
For a single scale-out followed by quiescence ($S=90$~s, $B=58$), $N\in\{1{,}000,5{,}000,20{,}000\}$ and $\Thold\in\{300,600,1200,3600\}$~s: ``no expiry'' in all 12 uniform-gate cells agrees with~\eqref{eq:Thold}, and adding $B\in\{20,100,300\}$ gives 48 of 48 agreements. Expiry counts show the cliff: at $N=5{,}000$ uniform-gate expiry is 69{,}884 messages at $\Thold=300$~s (convergence 930~s), 19{,}873 at 600~s and 0 at 1{,}200~s, while graded tolerance gives 33{,}850 at $\Thold=300$~s with faster convergence (870~s); at $N=20{,}000$ even $\Thold=1{,}200$~s leaves 960{,}621 expiries and only $\Thold=3{,}600$~s reaches zero (3{,}510~s).

An 81-cell sweep---activity $\{\text{equal},\text{skewed},\text{extreme}\}\times\Tscan\in\{15,30,60\}$~s$\times\Thold\in\{60,300,600\}$~s$\times\nu\in\{0.01,0.03,0.05\}$~s$^{-1}$ (40 repetitions, $B=58$)---finds graded tolerance never worse than same-window blocking (saving 22.8--94.9\,\%) with zero misrouting. Expiry appears only at $\Thold=60$~s (27 cells, up to 23{,}440 messages, where $W_0$ is truncated to $\Thold$) and at $\Thold=300$~s with $\Tscan=60$~s (9 cells, up to 1{,}271), consistent with~\eqref{eq:Thold}; at $\Thold=600$~s expiry is zero.

\subsection{Direct Check of Theorem~3 and the Lease Automaton}
We record every bot's continuous stale interval and, at each start $t_0$, the Theorem~3 bound $W_r+(\lceil K_0/B\rceil+1)\Tscan$ with $K_0$ the number of bots stale at $t_0$. Over 40 churn runs per configuration (26{,}676--39{,}365 intervals each): at $B=58$ the mean per-run maximum stale duration is 170.3~s ($\nu=0.03$) and 150.2~s ($\nu=0.05$), the largest interval is 239~s against a bound of 378.9~s, and no interval violates its bound (worst ratio 0.71 / 0.74; zero expiries). At $B=20$ the mean maximum rises to 369.1 / 327.6~s, the largest interval is 556 / 557~s against bounds of 678.9 / 648.9~s (worst ratio 0.94), and 1{,}246.5 / 890.9 messages expire on average. The bound is conservative, with at least 26\,\% slack in the worst interval.

For Theorem~4 we enumerate the 16 clock corners ($\pm\Delta$, $1\pm\rho$) and draw 200{,}000 random grants and reconnects with continuous offsets and rates. With $\Llease=30$~s, $\Delta=50$~ms and $\rho=10^{-4}$ ($\Gguard=0.113$~s), all corners have positive slack (minimum 7~ms), no handoff yields overlapping valid leases, the wait has mean 15.1~s, P99 29.81~s and maximum 30.20~s, and the $\Thold$ condition is 60.2~s. This validates the clock rule only; the multi-gateway data path is not implemented.

\subsection{Containerized Prototype}
Time constants are compressed by two ratios. At $60\times$: $\Tscan$ 0.5~s, $\Thold$ 5~s, tolerance caps 5{,}000, 2{,}315, 515 and 365~ms, while the quiet window stays at 30~s, never satisfied inside a 28~s scenario, so graded tolerance must carry the load. At $10\times$: $\Tscan=3$~s, $\Thold=30$~s, caps 30{,}000/13{,}890/3{,}090/2{,}190~ms over 180~s with changes at 40, 70 and 100~s, exercising the uniform window path. Five and three repetitions are run per scenario; at 1{,}000 clients with 3$\times$ rate scaling observed sends average 60\,\%/17\,\%/23\,\%, and each scenario carries about 16k ($60\times$) or 100k ($10\times$) messages.

At $60\times$ (Table~\ref{tab:proto}), disabling the fence (\texttt{ring}) causes $206.2\pm35.0$ misroutes in 28~s; enabling it removes misrouting and flushes all 669 held messages after reconnection with zero expiry, at the price of message P99 rising from 3.1 to 1{,}418~ms. Sticky has zero misroutes and failures and only 415.4 stale services with P99 3.2~ms because the removed instance keeps running. Blocking ($S=30$~s) migrates nothing and expires $1{,}921.6\pm317.6$ messages. Graded tolerance cuts expiry to $1.2\pm1.1$ while migrating 512.6 bots and flushing 411.6 of 412.8 held messages; against a uniform 1~s tolerance, migrations fall from 749 to 512.6, held messages from 1{,}125 to 413 and P99 from 2{,}369 to 550~ms, and unacknowledged messages drop from $2{,}530.8$ to 1.8. Restarting the gateway at 12~s disconnects all 1{,}000 clients (5{,}132 failed reconnects, P50/P99 reconnect 1{,}374/1{,}637~ms), after which misrouting is zero and all 183 held messages flush (14.2 in-flight messages unacknowledged): recovery is governed by gateway unavailability, not migration scheduling.

\begin{table}[t]
\caption{Prototype Runs at $60\times$, 28~s, $N=1{,}000$ (5-run means; key std.\ in text)}
\label{tab:proto}
\centering\scriptsize
\setlength{\tabcolsep}{2.5pt}
\begin{tabular}{@{}lrrrrr@{}}
\hline
Scenario & Misr. & Expired & Held/flushed & Migr. & P99 (ms) \\
\hline
Ring ($B{=}50$) & 206.2 & 0 & 0 / 0 & 766 & 3.1 \\
Fence ($B{=}50$) & 0 & 0 & 669 / 669 & 766 & 1{,}418 \\
Block $S{=}30$~s & 0 & 1{,}922 & 2{,}531 / 0 & 0 & 3.5 \\
Unif.\ 1~s & 0 & 15.0 & 1{,}125 / 1{,}110 & 749 & 2{,}369 \\
Graded & 0 & \textbf{1.2} & 413 / 412 & 513 & 550 \\
Sticky + graded & 0 & 0 & 0 / 0 & 513 & 3.2 \\
\hline
\multicolumn{6}{@{}l}{For Block, 2{,}531 held $=$ 1{,}922 expired $+$ 609 still queued at run end.} \\
\end{tabular}
\end{table}

At $10\times$, blocking ($S=30$~s, $B=50$) after the last change at 100~s migrates 253 bots in 6 rounds from 132~s to 147~s; the last batch waits 47~s, beyond $\Thold=30$~s, and 6{,}346 messages expire as~\eqref{eq:Thold} predicts. Halving the batch to 25 lengthens rounds to 11 (expiry 7{,}647), whereas $S=0$ empties staleness promptly (wait 17~s, expiry 0). Graded tolerance ($S=30$~s, $B=50$) expires only $11.0\pm1.0$ messages with 514.3 migrations. Message P99 is 3.5--24.1~s while reconnect P99 is 10--23~ms: over 99.9\,\% of message P99 is timer waiting, so absolute latencies are not extrapolated; the prototype supports delivery-outcome ratios. Forcing failure of plugin-2 at 120~s with ring update at 123~s ($\mathrm{det}=3$~s): fence with graded tolerance has $228.0\pm64.1$ delivery failures all inside the detection window, zero misroutes, 12 expiries and recovers in $37.2\pm0.6$~s; fence with blocking takes $58.4$~s and expires 11{,}480 messages; sticky suffers $5{,}895.3\pm1{,}213.9$ failures---about 27 times fence's---and recovers in 58.5~s.

\subsection{Baselines and Boundaries}
Against a fixed-parameter baseline (window 30~s, batch 20, cooldown 300~s, no fence), under 45-s churn (30 repetitions) the baseline incurs 73{,}692 misroutes and cost 73{,}798; fence with graded tolerance at the same batch gives 0 misroutes and cost 1{,}294, the remaining 1{,}124 expiries caused by batch 20 violating~\eqref{eq:Thold} (which requires $\Thold\ge570$~s); at batch 58, graded costs 126.0 with zero expiry. A threshold baseline that opens the gate at 25\,\% stale proportion stalls under churn because residual staleness stays below 25\,\% (4{,}012 expiries, no convergence even at $B=300$). On Rendezvous (HRW) hashing at $B=300$ (40 runs), graded costs 124.5 versus 123.4, with ownership-change fractions 0.344 and 0.317.

Boundaries: the prototype is single-host and single-gateway, without P5 or cross-gateway queue transfer, and its near-zero RTT latencies do not extrapolate; simulator and prototype share calibration although independently implemented; $10^5$-bot scale is simulation-only and requires P7 backpressure beyond measured memory budgets; Theorem~3 is checked by targeted simulation, and Theorem~4 covers safety and handoff wait only.

\section{Conclusion}
We separated migration gating (when to migrate) from delivery semantics on stale bindings for cloud-native WebSocket connections. Under a single-gateway single-writer model with stateless gateways, fallible instances and an epoch-checked write path, ring forwarding cannot guarantee both correctness and convergence, sticky forwarding requires the old instance to survive, and among the three canonical stale-binding dispositions fence-and-hold is the only one giving zero misrouting, bounded staleness and delivery availability. We gave exact convergence counting, a churn staleness bound, budget-inverted formulas for quiet window, cooldown, batch cap and hold deadline, and a lease-based multi-gateway extension proved safe under bounded clock skew. Simulation, state-space checking, targeted checks of the bounds and a WebSocket prototype confirm the bounds and show that graded tolerance beats uniform windows at feasible batches.

Boundaries: the multi-gateway lease extension is proved for safety and handoff wait on an abstract automaton, while its data path (P5, cross-gateway queue transfer) is unimplemented; the prototype is single-host; at fixed write budgets scale is bounded by hold deadline and memory ($N=5{,}000$ needs $\Thold\gtrsim930$~s); rankings break at over-budget batches. Future work: a multi-node prototype with leases and P5, trace-driven activity, coupling with connection-layer migration to shorten $\Tint$, and production trials.

\bibliographystyle{IEEEtran}
\bibliography{refs}

\begin{IEEEbiography}[{\includegraphics[width=1in,height=1.25in,clip,keepaspectratio]{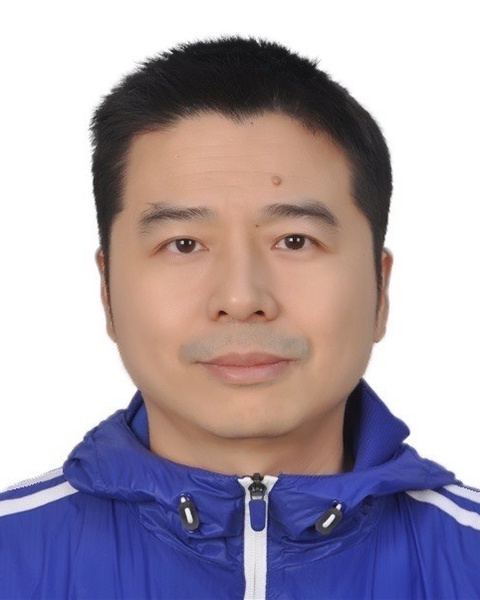}}]{Yirong Zhuang}
received the M.S. degree in Communication and Information Systems from Sun Yat-sen University, Guangzhou, China, in July 2001. He is currently a Senior Engineer with the R\&D Cloud Operation Center, China Telecom Research Institute, Guangzhou, China. His research interests include content delivery networks (CDNs), IP networks, cloud computing, network function virtualization, and traffic engineering for large-scale gateways.
\end{IEEEbiography}

\end{document}